\documentclass
[aps,a4paper,
pra,
preprint,
showpacs,
preprintnumbers,
superscriptaddress,
amsmath,
amssymb
]
{revtex4-1}

	\usepackage{graphicx}
	\usepackage{pgfplots}
	\pgfplotsset{compat=1.12}
	\usepackage{dcolumn}
	\usepackage{multirow}
	\usepackage{bm}
	\usepackage{color}
	\usepackage{url}
	\usepackage{tabularx}
	\usepackage{array}
	\usepackage{booktabs}
	\usepackage{comment}
	\usepackage{footnote}
	\usepackage[normalem]{ulem}
	\usepackage{makecell}

	\usepackage{epstopdf}
	\usepackage{soul}
	
	\usepackage[T1]{fontenc}
	\usepackage[utf8]{inputenc}
	\usepackage[english]{babel}
	
	\usepackage{braket}
	
\begin{document}

\title{Magnetic structure and switching in amorphous Sm$_{0.17}$Co$_{0.83}$/Tb$_{x}$Co$_{1-x}$ bilayer films}

\newcommand{\Uppsala}{Department of Physics and Astronomy, Uppsala University, Box 524, SE-75120 Uppsala, Sweden}
\newcommand{\Uppsalatwo}{Department of Electrical Engineering, Uppsala University, Box 534, SE-75121 Uppsala, Sweden}
\newcommand{\Reykjavik}{Science Institute, University of Iceland, Dunhaga 3, Reykjavik IS-107, Iceland}
\newcommand{\ALS}{Advanced Light Source, Lawrence Berkeley National Lab, One Cyclotron Road, Berkeley, CA 94720 USA}

\author{Sebastian George}
    \affiliation{\Uppsala}

\author{Viktor Djurberg}
    \affiliation{\Uppsala}

\author{Fridrik Magnus}
    \affiliation{\Reykjavik}

\author{Alpha T. N'Diaye}
    \affiliation{\ALS}

\author{Parul Rani\footnote{Current affiliation: 
Institut f\"ur Materialwissenschaft, Technische Universit\"at Darmstadt, Darmstadt, Germany}}
    \affiliation{\Uppsala}

\author{Jitendra Saha\footnote{Current affiliation: Sahibganj College, Sahibganj, India}}
    \affiliation{\Uppsala}

\author{Gabriella Andersson}
    \affiliation{\Uppsala}
    
\date{\today}

\begin{abstract}
We investigate the magnetic properties of amorphous bilayers consisting of ferrimagnetic Tb$_x$Co$_{1-x}$ ($x=0.18$--$0.26$, thickness 5--20 nm), deposited on top of a 20 nm thick layer of ferromagnetic Sm$_{0.17}$Co$_{0.83}$, with uniaxial in-plane anisotropy. Magneto-optical Kerr effect measurements show that the bilayers have an effective uniaxial in-plane magnetic anisotropy below a critical TbCo layer thickness $D_{c}$ of around 6--8 nm, whereas above this thickness the TbCo layer exhibits perpendicular anisotropy. This value is more than double that of single TbCo films of the same composition, where $D_{c}$ is in the range 2--3~nm. Bilayers with perpendicular magnetic anisotropy components exhibit significantly different magnetic properties as compared to single TbCo films, giving access to a range of new coercive field and magnetic moment combinations. The remanent magnetization structure and magnetic switching behavior within the bilayers is studied using a combination of x-ray circular magnetic dichroism measurements and micromagnetic simulations. When the Tb content, $x$, is below the room temperature compensation point, $x_{\mathrm{comp}}\approx0.22$, the SmCo and TbCo net moments are in parallel alignment at the interface between the two layers. Above the TbCo compensation point, this alignment becomes antiparallel, due to the dominating Co-Co exchange interaction across the interface. The enhanced tunability introduced by the SmCo underlayer is relevant for potential applications.
\end{abstract}

\maketitle

\section{Introduction}
Rare earth-transition metal (RE-TM) alloys are well known for their magnetic properties, in particular their large magnetic anisotropy. Crystalline Nd-based permanent magnets have the highest energy products of any ferromagnets \cite{sagawa_hirosawa_yamamoto_fujimura_matsuura_1987}, while crystalline Sm$_2$Co$_{17}$ and SmCo$_5$ permanent magnets have slightly lower energy products, but much higher Curie temperatures, making them suitable for high-temperature applications \cite{buschow_naastepad_westendorp_1969,magmamagnets_2020}. Compared to the crystalline alloys, amorphous RE-TM alloys tend to have weaker magnetic anisotropy, due to the lack of long range order in the materials. 
However, they have an advantage when it comes to tunability of magnetic properties such as saturation magnetization and anisotropy \cite{magnus2013,Frisk2016jphysd49,chen_hegde_cadieu_1992}, which has led to the use of several amorphous RE-TM alloys in industrial applications \cite{sato1986magneto,kaiser2007spin,kim2001amorphous}.

The current study focuses on enhancing the tunability of the magnetic properties of thin amorphous TbCo films via the introduction of an amorphous SmCo underlayer. This is motivated by the technological applications of amorphous TbCo, in the 1980s and 1990s for data storage \cite{cain1988,freitas1994,cain_kryder_1990} and more recently as a candidate for all-optical switching (AOS) technologies \cite{alebrand2012,alebrand2014,tang2015,tang2016,Moreno2017} and spintronics applications \cite{liu2015,tolley2015,Kiphart2025_Co-TbCo}. In these contexts, where the sample magnetization state is to be both measured and manipulated, a high degree of control over the magnetic properties is critical.

Amorphous SmCo and TbCo are similar chemically \cite{zhou_fiete_2020}, but their magnetic properties are quite different. While amorphous SmCo is ferromagnetic, the ferrimagnetic ordering of TbCo implies that there is a compensation point, dependent on both temperature and the Tb content $x$ in the Tb$_{x}$Co$_{1-x}$ alloy, where the net magnetization is zero due to equal and opposite individual moment contributions from the Tb and Co sublattices. At room temperature, this occurs for the compensation composition $x_\mathrm{comp}\approx0.22$ \cite{alebrand2012,Frisk2016jphysd49}. In addition to their composition dependence \cite{magnus2013,chen_hegde_cadieu_1992,Frisk2016jphysd49}, the magnetic properties of amorphous SmCo and TbCo may also be affected by the film deposition conditions. For example, for amorphous SmCo films it has been shown that applying an in-plane magnetic field as weak as 12 mT during deposition results in a strong uniaxial in-plane anisotropy \cite{magnus2013,chen_hegde_cadieu_1992}. By contrast, TbCo films have a strong perpendicular magnetic anisotropy (PMA) that is hardly affected by in-plane deposition fields of at least 130 mT \cite{Frisk2016jphysd49}. The appearance of magnetic anisotropy in amorphous SmCo and TbCo films is not yet fully understood but is believed to be related to short-range configurational ordering, induced by the applied field in the case of SmCo~\cite{magnus2013,Magnus.2014} and the nucleation and growth direction in the case of TbCo~\cite{Harris.1992,thorarinsdottir.2023,Prasad_2023_a-TbCo-sim}. The temperature dependence of magnetization, PMA and coercivity in TbCo has recently been modelled using atomistic spin dynamics simulations \cite{Prasad_2023_a-TbCo-sim}. The obtained compensation and Curie temperatures were consistent with experimental reports \cite{alebrand2012} and with another computational study \cite{Moreno2017}. The total uniaxial anisotropy was found to be dominated by the Tb sublattice, and thus strongly dependent on the Tb moment. 
The current study presents the combined effects of both a deposition field and a SmCo underlayer on the TbCo magnetic properties, and how these change with TbCo thickness. 

Previous studies on heterostructures combining TbFe and GdFe \cite{kobayashi_tsuji_tsunashima_uchiyama_1981,mangin_sulpice_marchal_bellouard_wernsdorfer_barbara_1999,canet_mangin_bellouard_piecuch_schuhl_2001,mangin_bellouard_andrieu_montaigne_ohresser_brookes_barbara_2004,hauet_mangin_mccord_montaigne_fullerton_2007} demonstrate the rich magnetic switching behavior that can be observed when multiple RE-TM alloys are paired in adjacent layers. TbFe, like TbCo, is a hard magnet with a PMA, whereas GdFe is magnetically soft and its magnetization will therefore preferably lie in the film plane. The combination of exchange coupled soft/hard bilayers is known as an exchange-spring magnet, and has been studied extensively in multiple materials systems~\cite{Fullerton.1998,Magnus.2016}. Another example of such a spring magnet with crossed anisotropies is amorphous TbCo/CoAlZr bilayers, where the effective anisotropy and coercivity could be tuned by varying the thickness of the soft, in-plane anisotropy CoAlZr layer~\cite{Thorarinsdóttir.2021}. A recent investigation of Co/TbCo bilayers by Kiphart \textit{et al.} \cite{Kiphart2025_Co-TbCo} demonstrates the possibility of tuning the compensation point in the TbCo layer through the proximity to a soft ferromagnetic Co underlayer, thereby pushing the compensation composition at a fixed temperature towards higher Tb content. For Tb-dominated samples, a sufficiently thick Co layer would result in exchange-spring behaviour, whereas paramagnetic TbCo layers would obtain local ferrimagnetism through exchange coupling to Co. The SmCo/TbCo bilayers studied here also have crossed in-plane and perpendicular anisotropies but, crucially, both layers have a very large anisotropy. To our knowledge, there are no published investigations of such bilayers.

This work is presented in two parts. First, the observed effects of a 20-nm Sm$_{0.17}$Co$_{0.83}$ underlayer on the magnetic properties of Tb$_{x}$ Co$_{1-x}$ are presented for several concentrations of Tb, in the range $x=0.18-0.26$. The magnetic properties investigated include coercivity $H_c$, measured perpendicular to the film plane, and the critical thickness $D_c$ of TbCo, below which the magnetic anisotropy changes from out-of-plane to uniaxial in-plane. In the second part, the magnetization switching behavior in the out-of-plane direction, and the remanent magnetic structure, as deduced from micromagnetic modelling, are presented for bilayer films with TbCo compositions above and below the compensation point. These properties are relevant for applications such as all-optical switching technologies and spintronics.

\section{Method} 

The samples were grown by DC magnetron sputtering in a UHV chamber with an average base pressure of $1.4\times10^{-8}$ mbar (maximum $3.7\times10^{-8}$ mbar). The films were co-sputtered from separate Sm (99.9\%), Co (99.99\%), and Tb (99.9\%) targets, with Al$_{0.70}$Zr$_{0.30}$ buffer and cap layers sputtered from a compound target (99.9\%). The sputtering gas was $2.7\times 10^{-3}$~mbar of Ar gas (99.999\%). An in-plane magnetic field (130 mT) was applied during growth by two permanent magnets built into the sample holder. The deposition setup and procedure is described in more detail by Frisk \textit{et al.} \cite{Frisk2016jphysd49}.

\begin{figure}
    \centering
    \includegraphics[width=16cm]{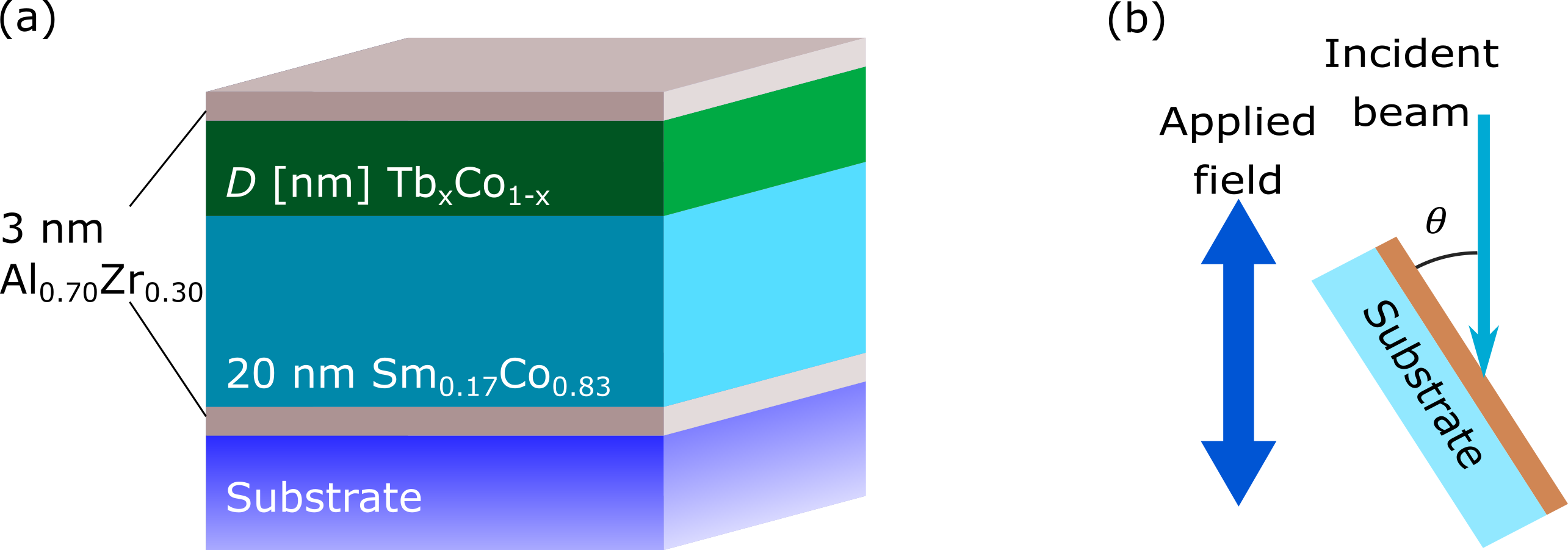}
    \caption{(a) SmCo/TbCO bilayer sample structure, with $2\leq D \leq 20$\,nm. The single Tb$_{x}$Co$_{1-x}$ films were identical, but without the SmCo layer. (b) Measurement geometry for the XMCD measurements. The magnetic field is always applied along the direction of the incident beam.}
   \label{fig:sample_structure}
\end{figure}

The sample series consists of Tb$_{x}$Co$_{1-x}$ films of different compositions, with and without a 20-nm Sm$_{0.17}$Co$_{0.83}$ underlayer, grown on Si(111) substrates with a native oxide layer. All samples had 3 nm thick amorphous Al$_{0.70}$Zr$_{0.30}$ buffer and cap layers. The buffer layer promotes amorphous growth of the magnetic films \cite{korelis_liebig_bjorck_hjorvarsson_lidbaum_leifer_wildes_2010}, while the cap layer protects against oxidation. The sample structure is shown schematically in Fig.~\ref{fig:sample_structure}(a). Rutherford Backscattering Spectrometry (RBS) measurements were taken for one reference sample of each composition at the Tandem Laboratory in Uppsala, Sweden, and SIMNRA \cite{mayer1997simnra} was used 
to determine the alloy compositions: $x=$~0.184(4), 0.194(4), 0.217(4), 0.244(2), and 0.264(5); denoted $x=$~0.18, 0.19, 0.22, 0.24, and 0.26, respectively, in the text. For each composition, single (TbCo) and bilayer (SmCo/TbCo) films with a range of TbCo layer thicknesses $D$ were produced, where 2 nm~$\leq D\leq 20$ nm. 
Two additional Tb$_{x}$Co$_{1-x}$ compositions ($x=$0.192(2) and 0.251(3), verified by RBS; denoted $x=0.19$ and $x=0.25$), were used in samples deposited on transparent MgO(001) substrates to allow for X-ray magnetic circular dichroism (XMCD) measurements. These two $x$ values were selected because they are on either side of the room-temperature compensation composition ($x_{\mathrm{comp}} \approx 0.22$ \cite{alebrand2012,Frisk2016jphysd49}).

Grazing-incidence x-ray diffraction (GI-XRD) with Cu K$_{\alpha}$ radiation ($\lambda = 1.54$ Å), and a grazing incidence angle of 1$^{\circ}$, was used to confirm that all samples were x-ray amorphous. The detector was scanned over a scattering angle range of 10$^{\circ}$--80$^{\circ}$. X-ray reflectivity (XRR) was used to determine the layer thicknesses, densities, and roughnesses, via fitting using the \textit{GenX} software \cite{bjorck2007genx}. This information was then used, e.g., for calculating saturation magnetization values from measured total magnetic moments. Examples of XRR and GIXRD data sets are found in the Supplementary material, together with thickness and roughness values.

Magnetic properties of the samples were investigated by magneto-optical Kerr effect (MOKE) measurements and vibrating sample magnetometry (VSM). Magnetization hysteresis loops, $M(H)$, were recorded at room temperature using polar and longitudinal MOKE (PMOKE and LMOKE), while total magnetic moments were determined by VSM. Fields of magnitudes up to 1425, 525, and 1500 mT were applied for PMOKE, LMOKE, and VSM measurements, respectively. Furthermore, LMOKE measurements were carried out over a range of azimuthal angles on a reference 20-nm-thick Sm$_{0.17}$Co$_{0.83}$ film, which confirmed the presence of a uniaxial in-plane magnetic anisotropy, in agreement with previous studies \cite{magnus2013,chen_hegde_cadieu_1992}. Thus, we expect that the SmCo layers in all bilayer samples also have an in-plane uniaxial anisotropy.

XMCD was used at beamline 6.3.1 of the Advanced Light Source at Lawrence Berkeley National Laboratory to measure element-specific $M(H)$ loops. Room temperature measurements were taken at the L$_{3,2}$ absorption edges for Co and at the M$_{5,4}$ absorption edges for Tb and Sm. In order to probe even the deepest parts of each bilayer, substrate luminescence detection was used \cite{sibley1968},  which required samples grown on transparent MgO substrates. For all measurements, the external magnetic field (up to 1900 mT), and thus the probed component of the sample magnetization, was parallel to the incident beam. The beam spot size was approximately 180 $\mu$m $\times$ 80 $\mu$m.
Each sample was measured at incident angles of $\theta=30^{\circ}$ and $\theta=90^{\circ}$ (shown in Fig. \ref{fig:sample_structure}(b)), referred to hereafter as "grazing" and "perpendicular", respectively. 

Micromagnetic simulations were performed using the MuMax3 software package \cite{vansteenkiste2014} in order to aid in the interpretation of the element-specific $M(H)$ loops.  
The details of the micromagnetic simulations are presented with the experimental results below.

\section{Results and Discussion}
\subsection{TbCo Critical Thickness}

\begin{figure}
    \centering
    \includegraphics[width=8cm]{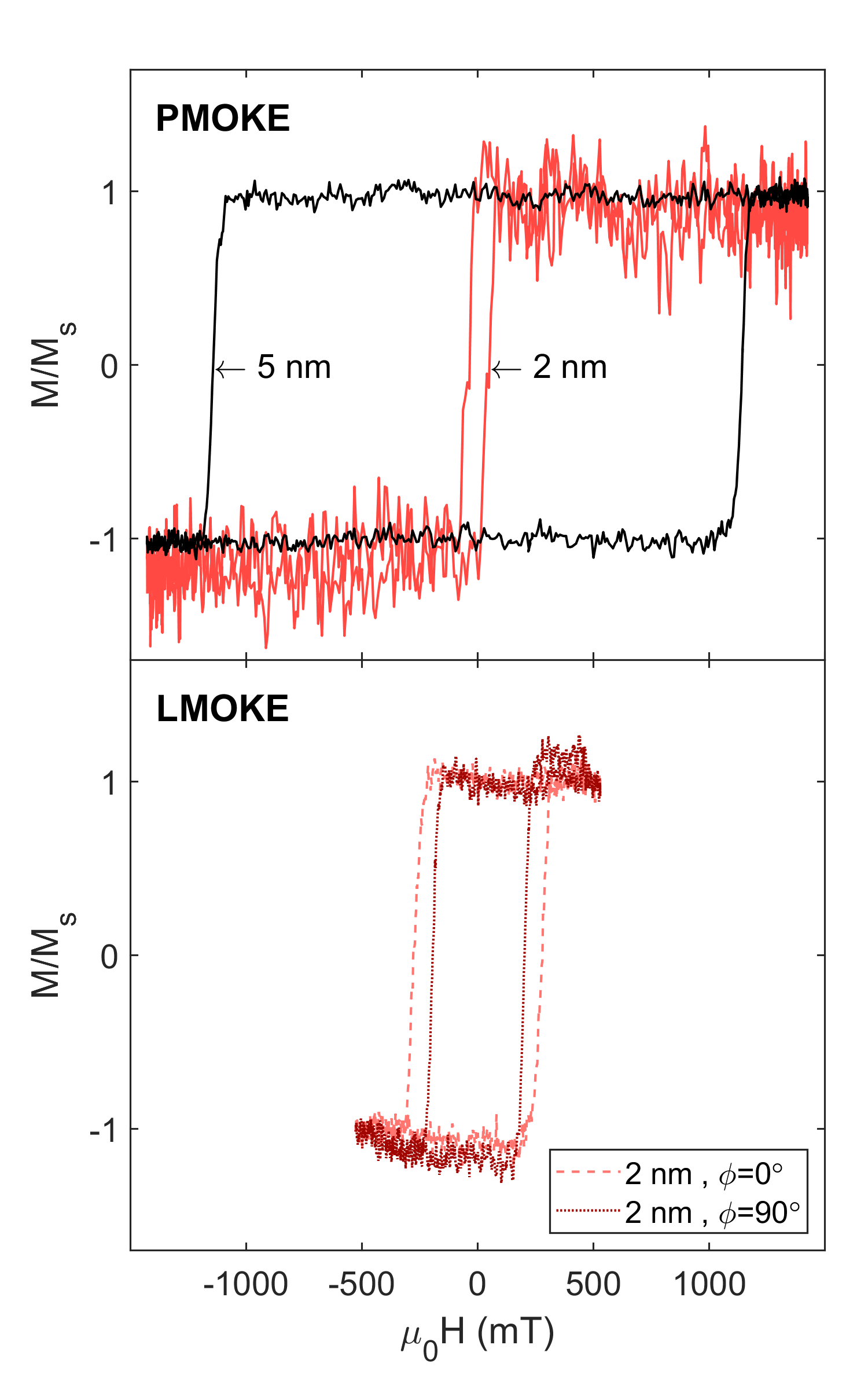}
    \caption{Top: normalized $M(H)$ loops measured with PMOKE for 2 nm and 5 nm Tb$_{0.19}$Co$_{0.81}$ films. Bottom: normalized $M(H)$ loops measured with LMOKE for the 2 nm Tb$_{0.19}$Co$_{0.81}$ film. The external field was applied both parallel ($\phi=0^{\circ}$) and perpendicular ($\phi=90^{\circ}$) to the deposition field direction.}
   \label{fig:MOKE_ref}
\end{figure}

The TbCo films and SmCo/TbCo bilayers exhibit very different magnetic behavior, as seen in MOKE measurements. The top panel of Fig.~\ref{fig:MOKE_ref} shows example PMOKE loops for 2 nm and 5 nm Tb$_{0.19}$Co$_{0.81}$ films on Si, demonstrating a large increase in coercivity with increasing film thickness. Films that are 7 nm and thicker have a coercivity greater than the maximum available field (1425 mT). The bottom panel shows LMOKE loops for the 2 nm film, with the in-plane field applied parallel ($\phi=0^{\circ}$) and perpendicular ($\phi=90^{\circ}$) to the deposition field. The high remanence and similar coercivities suggest that at this thickness, the film has an in-plane component to its magnetic anisotropy, but without a strongly preferred in-plane direction. Since the PMOKE response of any sample is around an order of magnitude stronger than the LMOKE response, the $M(H)$ loops show that the preferred magnetization direction in the 2 nm film is definitely in-plane. LMOKE measured on the 5 nm film yielded no detectable signal.

\begin{figure}
    \centering
    \includegraphics[width=8cm]{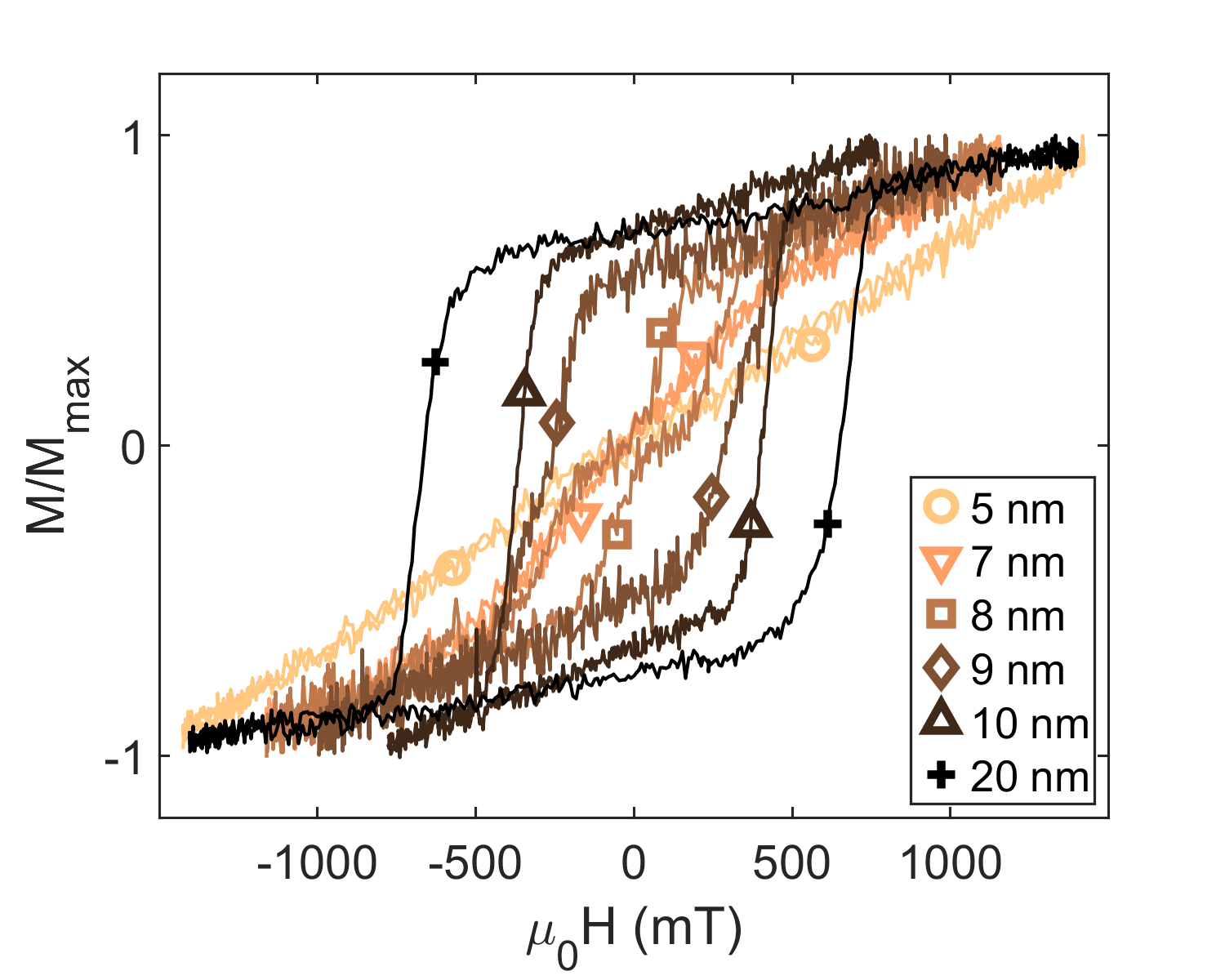}
    \caption{Normalized PMOKE hysteresis loops for bilayers with Tb$_{0.19}$Co$_{0.81}$ on 20 nm Sm$_{0.17}$Co$_{0.83}$. The legend indicates the TbCo layer thickness, $D$, and markers are added to help distinguish curves from different data sets. $M_{\mathrm{max}}$ is the recorded maximum magnitude of $M$. The SmCo film without any TbCo overlayer ($D=0$) has a purely paramagnetic response in PMOKE.}
   \label{fig:PMOKE_bilayers}
\end{figure}

The transition from in-plane to out-of-plane magnetic anisotropy with increasing TbCo thickness is demonstrated by the perpendicular hysteresis loops for SmCo/Tb$_{0.19}$Co$_{0.81}$ bilayers shown in Fig.~\ref{fig:PMOKE_bilayers}. For bilayers with $D<8$ nm, no remanence is observed, suggesting that these bilayers have entirely in-plane magnetic anisotropy. Given that the reference SmCo film has a uniaxial in-plane anisotropy, and therefore a linear, paramagnetic, response in PMOKE measurements, it is expected that the anisotropy of these bilayers is similar. The bilayer with $D=8$ nm exhibits a pinched loop, reminiscent of loops typically observed for materials with stripe domains. However, domain widths observed by Kerr microscopy on these samples (see Supplementary material) are on the order of micrometers, i.e. much larger than stripe domains. The $M(H)$ loops for bilayers with $D>8$ nm are fairly square, with a linear background that is assumed to come from the SmCo layer being magnetized along its hard out-of-plane axis. PMOKE measurements of the remaining samples showed similar trends to those in Figs.~\ref{fig:MOKE_ref} and~\ref{fig:PMOKE_bilayers} for each value of $x$, with the exception of bilayers with $x=0.22$, where no conclusive data could be obtained. We note that $x\approx 0.22$ is the compensation point at room temperature, and the sample properties are therefore extremely sensitive to small variations in temperature or TbCo composition.

\begin{figure}
    \centering
    \includegraphics[width=16cm]{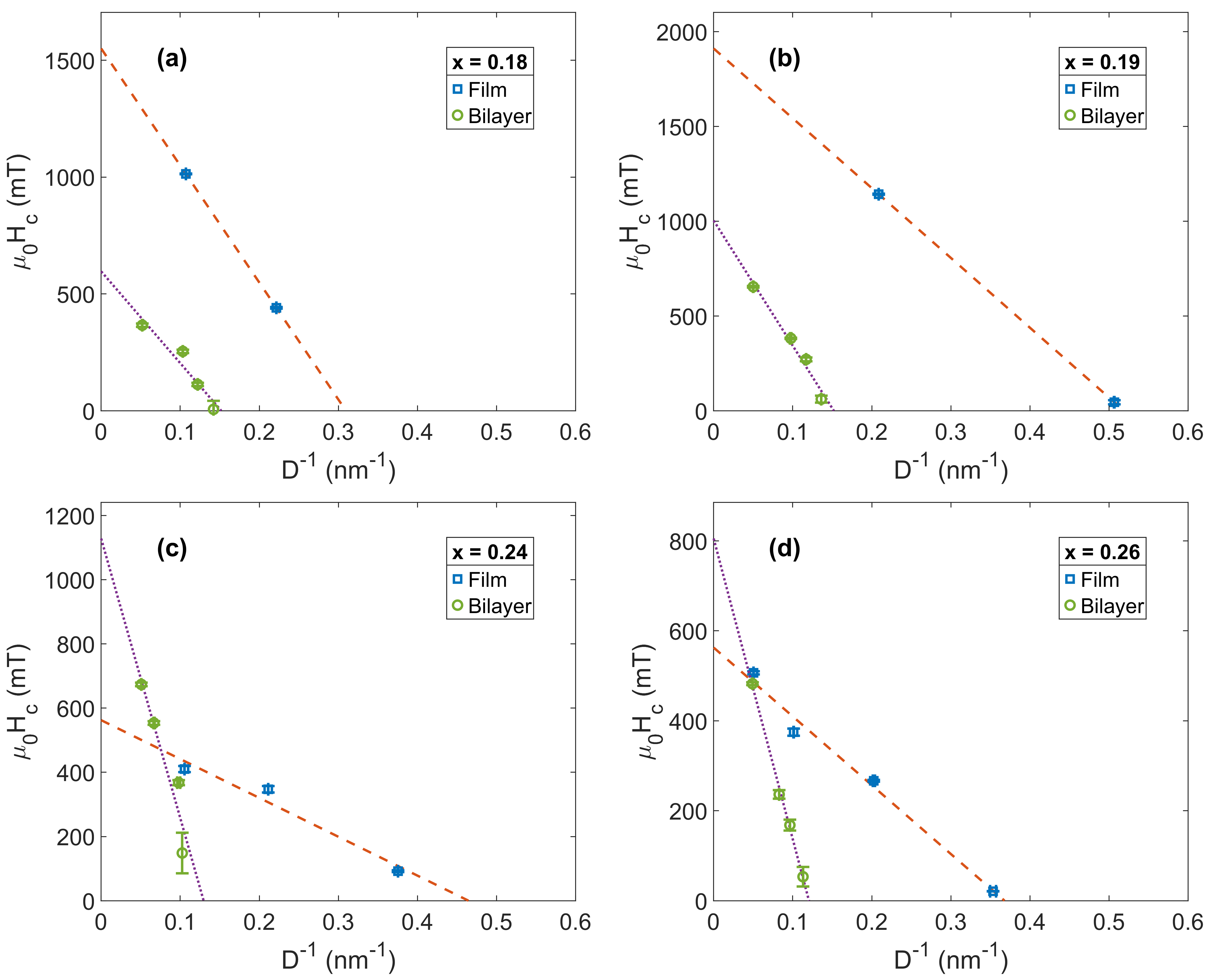}
    \caption{Coercive field plotted versus inverse TbCo layer thickness for Tb$_{x}$Co$_{1-x}$ films (squares) and SmCo/Tb$_{x}$Co$_{1-x}$  bilayers (circles) with (a) $x=0.18$, (b) $x=0.19$, (c) $x=0.24$, and (d) $x=0.26$. Dashed and dotted lines are linear fits of the film and bilayer data points, respectively. The extrapolated critical thicknesses, $D_c$, where $\mu_\mathrm{0}H_\mathrm{c}=0$ are listed in Table \ref{tab:Hcbulk_Dc}. Note that the vertical axis scale varies between the panels.}
   \label{fig:Hc_vs_Dinverse}
\end{figure}

The above data shows that a minimum critical thickness $D_c$ is required for TbCo films to display a perpendicular magnetic anisotropy and that this thickness is strongly affected by the presence of a SmCo underlayer. This has also been shown to be the case for a number of different non-magnetic buffer layers and different TbCo compositions \cite{thorarinsdottir.2023}, whereas the study on Co/TbCo bilayers \cite{Kiphart2025_Co-TbCo} focuses more on the impact of the Co underlayer thickness. In order to extract $D_c$ systematically, the coercivity $H_\mathrm{c}$ perpendicular to the film plane was plotted versus inverse TbCo layer thickness ($D^{-1}$) for each TbCo composition, as shown in Fig.~\ref{fig:Hc_vs_Dinverse}. $H_\mathrm{c}$ is expected to be proportional to $D^{-1}$ \cite{mauri_siegmann_bagus_kay_1987,tang_roos_mewes_demokritov_hillebrands_wang_1999,leighton_fitzsimmons_hoffmann_dura_majkrzak_lund_schuller_2002}, and hence linear fits were used. The critical thickness for each composition, with and without a SmCo underlayer, was taken at $\mu_\mathrm{0}H_\mathrm{c}=0$. The data collected in Table \ref{tab:Hcbulk_Dc} indicates that adding a SmCo layer increases the TbCo critical thickness by a factor of two to four.

\addtolength{\tabcolsep}{6pt}
\begin{table} 
\caption{Critical thicknesses $D_c$, where $\mu_0H_\mathrm{c}=0$ in the PMOKE loops, obtained from the fits in Fig. \ref{fig:Hc_vs_Dinverse} for Tb$_x$Co$_{1-x}$ films and SmCo/Tb$_x$Co$_{1-x}$ bilayers.}
\label{tab:Hcbulk_Dc}
\begin{tabular}{ccc} 
\hline\noalign{\smallskip}
\multirow{2}{*}{$x$} & \multicolumn{2}{c}{$D_c$ (nm)}  \\
\cline{2-3} & Tb$_x$Co$_{1-x}$ film & bilayer\\
\noalign{\smallskip}\hline\noalign{\smallskip}
0.184(4) & 3.2 & 6.2  \\
0.194(4) & 2.0 & 6.6  \\
0.217(4) & 2.8 & --  \\
0.244(2) & 2.1 & 7.2  \\
0.264(5) & 2.4 & 8.3  \\
\noalign{\smallskip}\hline
\end{tabular}
\end{table}
\addtolength{\tabcolsep}{-6pt}

Another observation from the results in Fig.~\ref{fig:Hc_vs_Dinverse} is that, by adding a SmCo underlayer, the TbCo coercivity can be reduced dramatically for a wide range of TbCo layer thicknesses for compositions below the compensation point ($x_{\mathrm{comp}}\approx 0.22$). However, for $x=0.24$ and $x=0.26$, i.e. in Tb-dominated samples, the bilayer films have higher coercivity than single TbCo films for thicknesses above roughly 13 and 20 nm, respectively. This agrees with the increase in $x_{\mathrm{comp}}$ observed when adding a Co underlayer \cite{Kiphart2025_Co-TbCo}, since $H_c$ diverges at the compensation point: our $x=0.24$ bilayers are closer to compensation. Here it should be noted that the linear fits are done with only few data points, particularly for films with $x=0.18$ and $x=0.19$, albeit some are recorded near the crossover in coercivity versus thickness. Furthermore, it is reasonable to expect that as $D^{-1}$ approaches zero, $\mu_0H_\mathrm{c}$ values for TbCo films and SmCo/TbCo bilayers with 20\,nm SmCo should converge, implying that the linear relationship between $\mu_0H_\mathrm{c}$ and $D^{-1}$ is likely not valid for large $D$. We thus limit our conclusions to the $D<20$ nm region ($D^{-1}>0.05$\,nm$^{-1}$). The $x=0.26$ coercivity values very nearly coincide for $D=20$ nm (Fig.~\ref{fig:Hc_vs_Dinverse}(d)), but for the other compositions the film and bilayer coercivities in the large-$D$ limit differ considerably.


\subsection{Bilayer Switching}

\begin{figure}
    \centering
    \includegraphics[width=16cm]{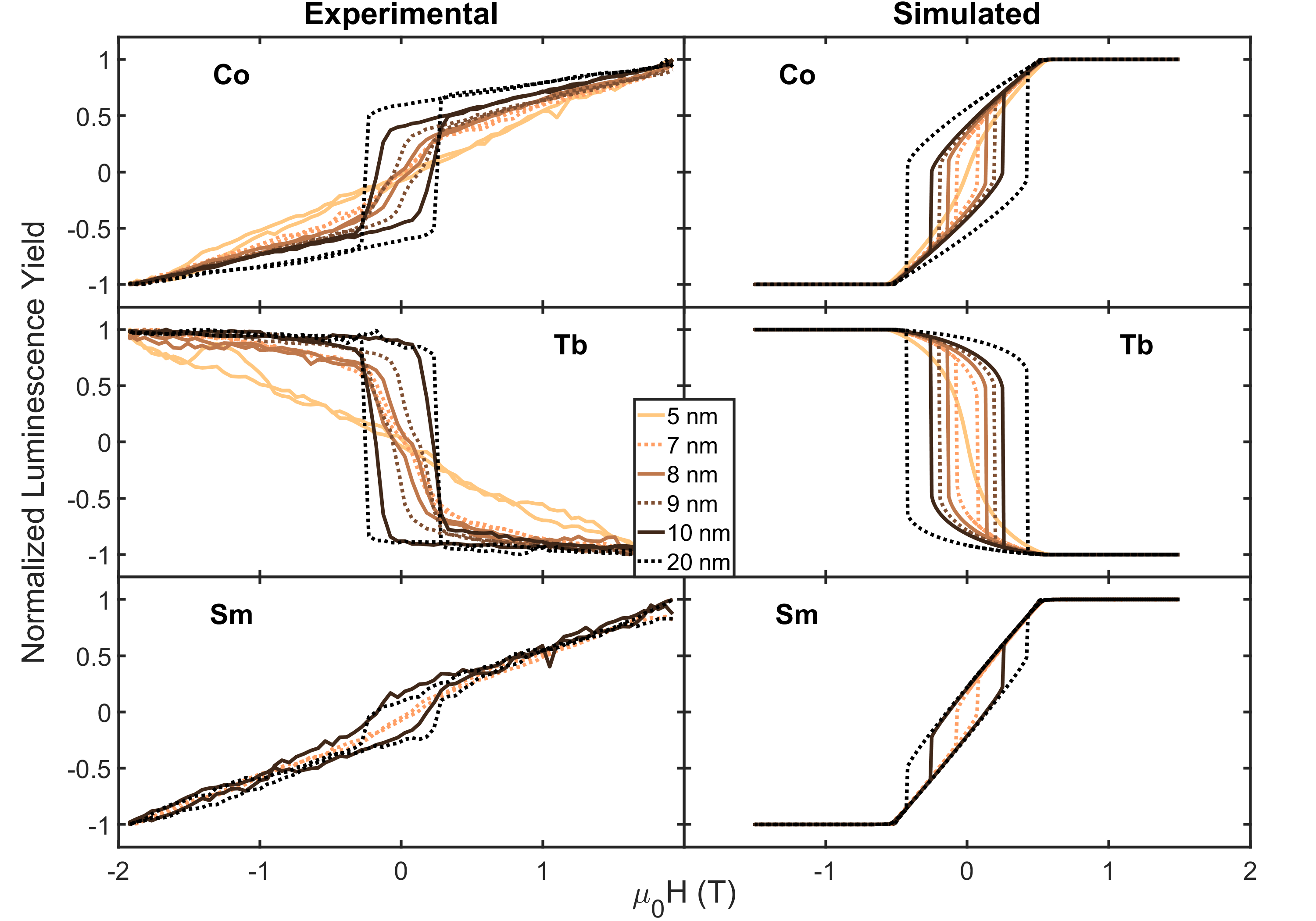}
    \caption{Element-specific experimental (left) and simulated (right) perpendicular $M(H)$ loops for SmCo/Tb$_{0.19}$Co$_{0.81}$ bilayers, i.e. below the compensation point. The legend indicates the TbCo layer thickness, $D$.}
   \label{fig:mumax_20nm_Tb18_perp_simvsexp}
\end{figure}

\begin{figure}
    \centering
    \includegraphics[width=16cm]{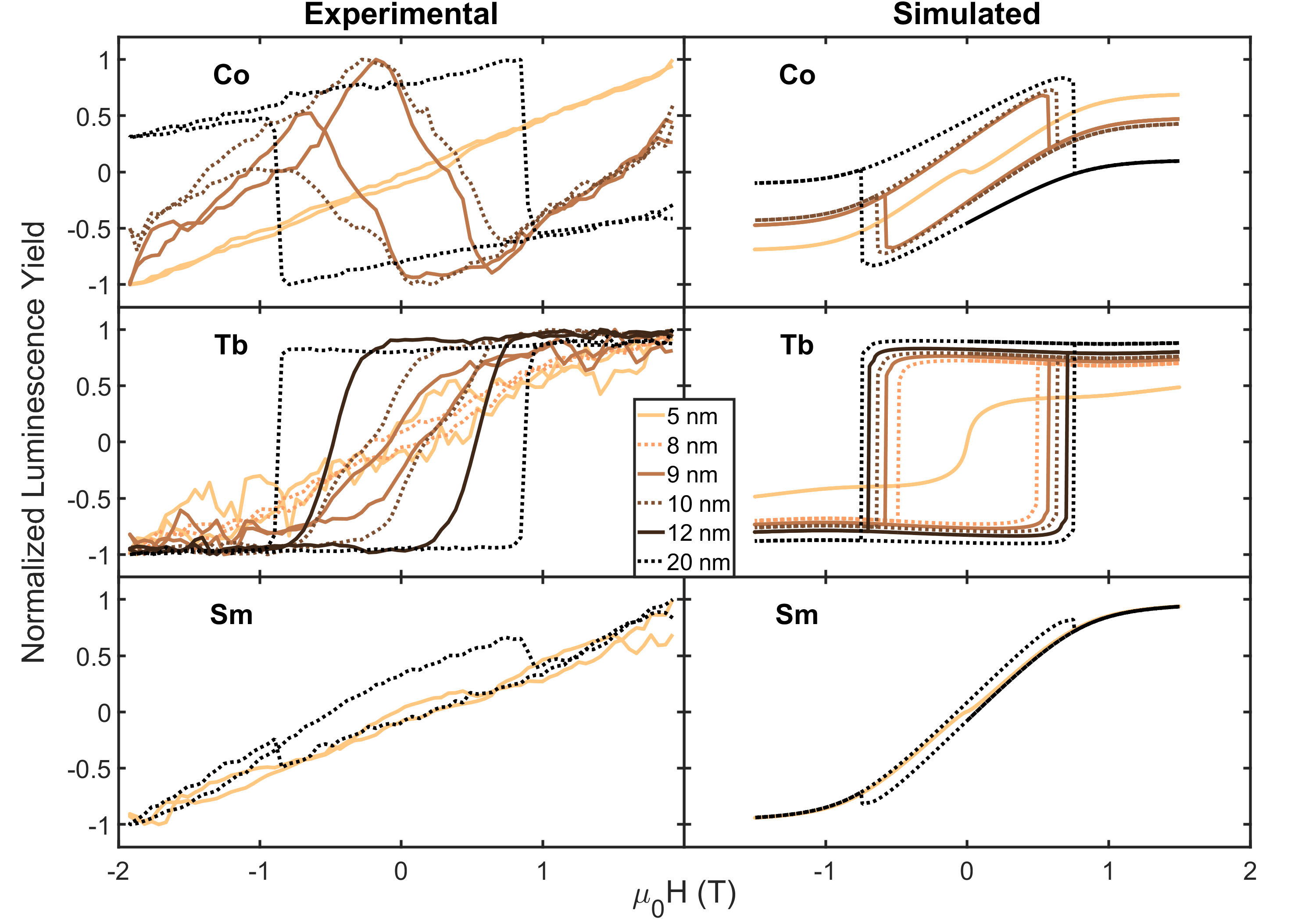}
    \caption{Element-specific experimental (left) and simulated (right) perpendicular $M(H)$ loops for SmCo/Tb$_{0.25}$Co$_{0.75}$ bilayers, i.e. above the compensation point. The legend indicates the TbCo layer thickness, $D$.}
   \label{fig:mumax_20nm_Tb24_perp_simvsexp}
\end{figure}

Element-specific $M(H)$ loops were collected by XMCD in order to provide more insight into the magnetic structure within the SmCo/TbCo bilayers and how the switching proceeds. Bilayers with TbCo concentration below ($x=0.19$) and above ($x=0.25$) the room-temperature compensation point were measured at perpendicular ($\theta =90^{\circ}$) and grazing ($\theta =30^{\circ}$) incidence. 
Figure \ref{fig:mumax_20nm_Tb18_perp_simvsexp} shows the perpendicular $M(H)$ curves for Co, Tb and Sm on the left and corresponding simulated $M(H)$ curves on the right, for a range of TbCo thicknesses, where the composition is below the compensation point, i.e. the TbCo magnetization is dominated by Co moments. Figure \ref{fig:mumax_20nm_Tb24_perp_simvsexp} shows corresponding data for $x>x_{\mathrm{comp}}$, where Tb moments dominate. It is important to note that each element-specific $M(H)$ loop originates from the part of the sample where the element is present. Thus the Co loops are the combined response of both top and bottom layers, whereas Tb and Sm loops probe only their respective alloy layer. Grazing incidence measurements can be found in the Supplementary material.

Micromagnetic simulations were carried out with the aim of qualitatively reconstructing the hysteresis loops for all elements simultaneously, for both perpendicular and grazing measurement configurations. This allows us to draw conclusions about the magnetic configuration throughout the bilayer structure, including the coupling between magnetic moments across the SmCo-TbCo interface. 

Qualitative agreement between experiment and simulation was deemed to be sufficient when a number of key features in the experimental $M(H)$ loops were reproduced. Specifically, the coercivity in Co- and Tb-specific loops should decrease with $D$, and $D=5$\,nm should yield zero coercivity and remanence. The Co-specific loops should furthermore have a hard-axis contribution with same ($x=0.19$) or opposite ($x=0.25$) polarity to the main loops, and the Sm-specific loops should have a small square-loop contribution superposed on the primary (hard axis) signal, with the same relative polarities of the contributions as for Co. Finally, one single set of materials parameters in the simulation needs to simultaneously reproduce Sm-, Tb- and Co-specific $M(H)$ loops for all measured values of $D$ and $\theta$. Simulations in the grazing geometry can be found in the Supplementary material.

All simulations used a mesh of $64\times64\times D_\mathrm{sim}$ cells, where $D_\mathrm{sim}$ was the simulated film thickness in nanometers, and each cell had dimensions of 4\,nm $\times$ 4\,nm $\times$ 1\,nm. Periodic boundary conditions were used, with 10 mesh repetitions in each direction in the \textit{x-y} plane. 
The films were modeled as follows: the first 20 nm of the mesh, representing Sm$_{0.17}$Co$_{0.83}$, had a uniaxial in-plane anisotropy ($K_{\mathrm{u}}^{\mathrm{SmCo}}$), while the remaining mesh, representing Tb$_{x}$Co$_{1-x}$, had perpendicular anisotropy. Additionally, the TbCo layer had to be divided into two regions, where the first 4 nm at the interface to SmCo had a lower anisotropy constant ($K_{\mathrm{u1}}^{\mathrm{TbCo}}$) than the rest of the TbCo layer ($K_{\mathrm{u2}}^{\mathrm{TbCo}}$). This could possibly be due to a proximity effect similar to that observed in the Co/TbCo bilayer system \cite{Kiphart2025_Co-TbCo}. Although TbCo is ferrimagnetic, it was modeled as a ferromagnet because the measurements were not taken near the compensation temperature $T_{\mathrm{comp}}$ for either composition \cite{Frisk2016jphysd49} ($T_{\mathrm{comp}}<250$\,K for $x=0.19$; $T_{\mathrm{comp}}>350$\,K for $x=0.25$). An external field was swept in 10-mT steps, and the output was the resulting magnetization component along the applied field direction, i.e. $M(H)$ loops. 
Simulated loops for the TbCo and SmCo layers were compared to the Tb- and Sm-specific experimental loops, respectively. For Co, the sum (for $x=0.19$) or difference (for $x=0.25$) of the simulated SmCo and TbCo loops were taken, after the contribution from each layer had been weighted based on its Co atom density. This was done because the Co moment and the net TbCo moment are aligned parallel and antiparallel for $x=0.19$ (Co-dominated) and $x=0.25$ (Tb-dominated), respectively.

The values of materials parameters that were used in the final simulations are listed in Table \ref{tab:mumax_params}. All saturation magnetizations $M_{\mathrm{s}}$ were measured with VSM on reference samples, and the SmCo exchange stiffness $A_{\mathrm{ex}}^{\mathrm{SmCo}}$ was taken from literature \cite{magnus2014} and kept fixed. Literature values for the TbCo exchange stiffnesses $A_{\mathrm{ex}}^{\mathrm{TbCo}}$ were in the range 1--4$\times10^{-12}$ J/m \cite{cain_kryder_1990,tang2016}. These parameters were allowed to vary somewhat while remaining close to literature values. The uniaxial anisotropy constants $K_{\mathrm{u}}$ of the layers were also allowed to vary until sufficient qualitative agreement between simulated and experimental $M(H)$ curves was reached, by the criteria described above. This was done because only one literature value could be found, for a single $x$ value: $K_{\mathrm{u}}^{\mathrm{Tb_{0.19}Co_{0.81}}}=4\times10^{4}$ J/m$^3$ \cite{cain_kryder_1990}. We note that the $K_{\mathrm{u}}$ values used in the simulations are within an order of magnitude of this reference, and that the lower anisotropy constants used in the near-interface region are comparable in size. The calculations of $K_u(T)/K_u(0)$ for TbCo \cite{Prasad_2023_a-TbCo-sim} do not give absolute anisotropy values.

Finally, the exchange interaction between the TbCo and SmCo layers at the interface was rescaled by a factor of -1 for $x=0.25$, \textit{i.e.}, above the compensation composition. This turned out to be absolutely necessary for reproducing the experimental results, given that the TbCo was modeled as a ferromagnet. As will be discussed further below, this change of sign in the exchange interaction is physically reasonable. The Co-Co exchange interactions are dominant in these materials, leading to antiparallel alignment of the net TbCo and net SmCo layer moments at the interface.

\addtolength{\tabcolsep}{6pt}
\begin{table} 
\caption{Values of saturation magnetization ($M_{\mathrm{s}}$), exchange stiffness ($A_{\mathrm{ex}}$), and uniaxial anisotropy constant ($K_{\mathrm{u}}$) used in the micromagnetic simulations. $K_{\mathrm{u1}}^{\mathrm{TbCo}}$ and $K_{\mathrm{u2}}^{\mathrm{TbCo}}$ correspond to the lower (near-interface) and upper regions of the TbCo layer, respectively, and $K_{\mathrm{u}}^{\mathrm{SmCo}}$ is in-plane.}
\label{tab:mumax_params}
\begin{tabular}{lcc} 
\hline\noalign{\smallskip}
& $x=0.19$ & $x=0.25$  \\
\noalign{\smallskip}\hline\noalign{\smallskip}
$M_{\mathrm{s}}^{\mathrm{SmCo}}$ ($10^5$ A/m) & 5.2 & 5.2 \\
$M_{\mathrm{s}}^{\mathrm{TbCo}}$ ($10^5$ A/m) & 2.2 & 2.7  \\
$A_{\mathrm{ex}}^{\mathrm{SmCo}}$ ($10^{-12}$ J/m) \cite{magnus2014} & 20 & 20 \\
$A_{\mathrm{ex}}^{\mathrm{TbCo}}$ ($10^{-12}$ J/m) \cite{cain_kryder_1990,tang2016} & 2 & 0.8  \\
$K_{\mathrm{u}}^{\mathrm{SmCo}}$ ($10^{4}$ J/m$^3$) & 0.5 & 1  \\
$K_{\mathrm{u1}}^{\mathrm{TbCo}}$ ($10^{4}$ J/m$^3$) \cite{cain_kryder_1990} & 4 & 2.5  \\
$K_{\mathrm{u2}}^{\mathrm{TbCo}}$ ($10^{4}$ J/m$^3$) & 18 & 20  \\
\noalign{\smallskip}\hline
\end{tabular}
\end{table}
\addtolength{\tabcolsep}{-6pt}

\begin{figure}
    \centering
    \includegraphics[width=8cm]{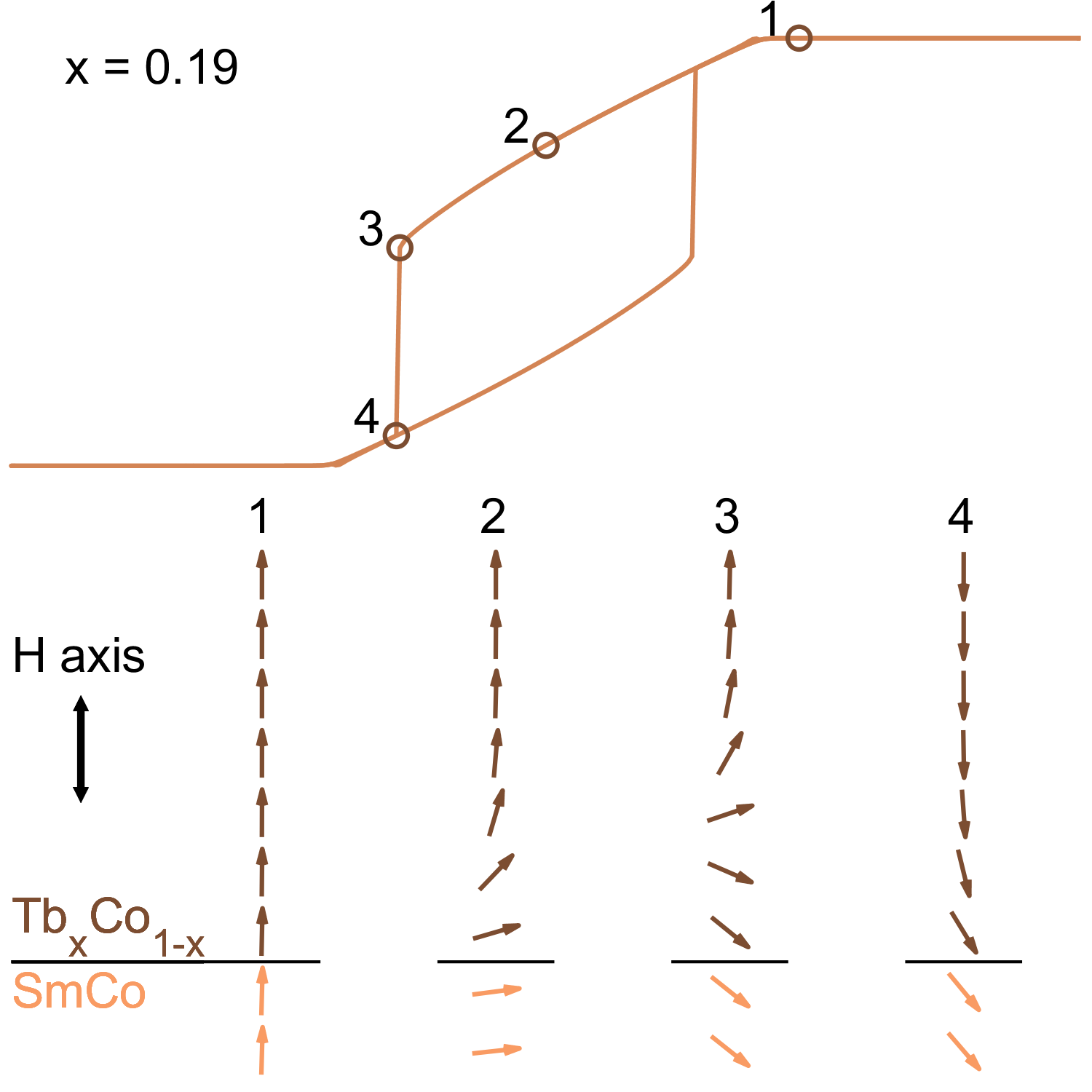}
    \includegraphics[width=8cm]{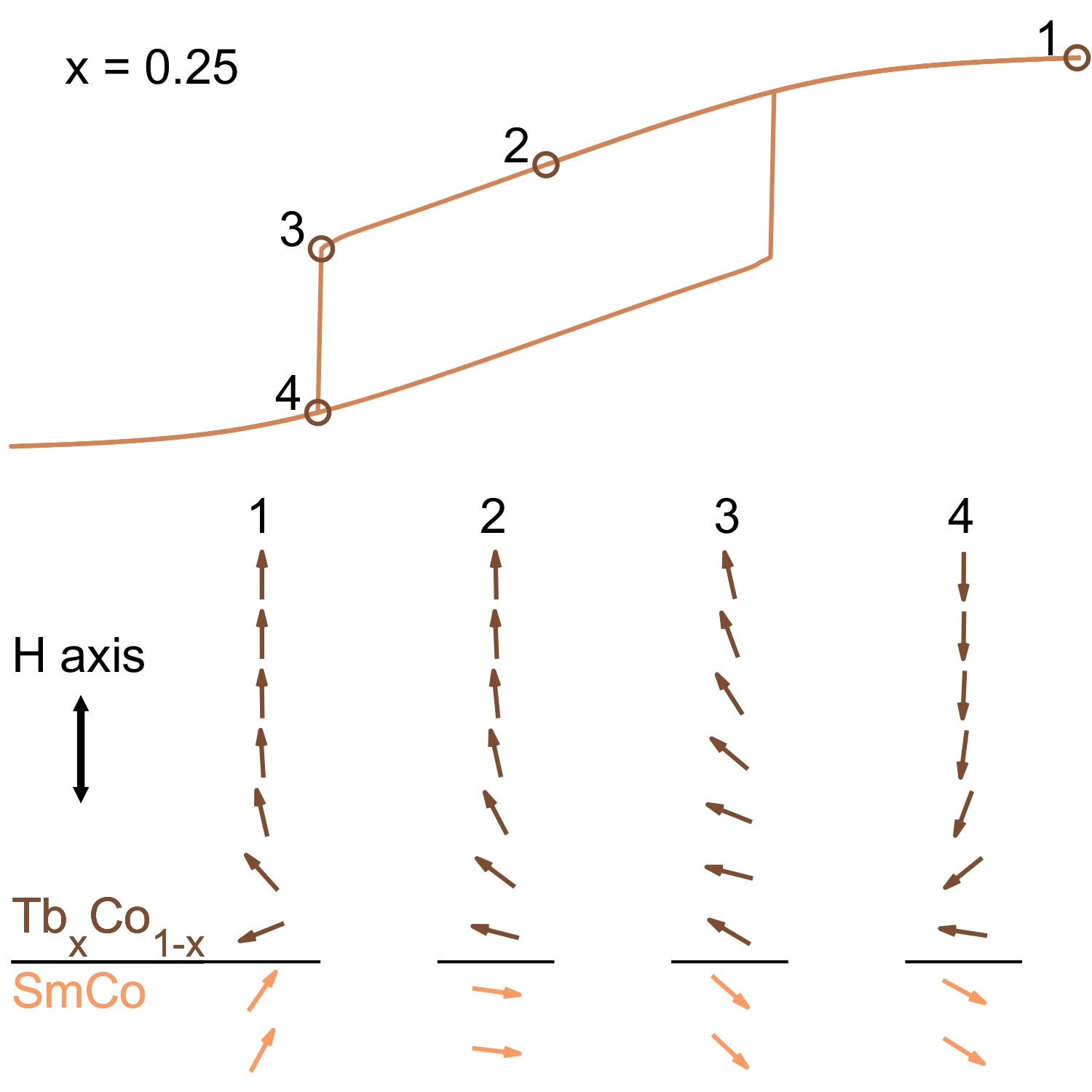}
    \caption{Simulated perpendicular $M(H)$ loops with the magnetic structure for bilayers with a 20 nm Tb$_x$Co$_{1-x}$ layer for $x=0.19$ (left) and $x=0.25$ (right) \cite{georgethesis2020}. Each row corresponds to a 2 nm thick cross section, and each arrow indicates the direction of the net magnetic moment at a given depth. The bottom 16 nm of SmCo and top 6 nm of TbCo are not shown, as the magnetization in these regions approximately matches the bottom and top rows shown here, respectively. Point 2 in each loop corresponds to $\mu_0H=0$.}
   \label{fig:mumax_20nm_perp_switching}
\end{figure}

We also note certain quantitative discrepancies between the simulated and experimental curves for both compositions. The saturation field $H\mathrm{_s}$, determined primarily by the SmCo anisotropy constant $K\mathrm{_u^{SmCo}}$, is obviously lower for the simulated curves. However, while increasing $K\mathrm{_u^{SmCo}}$ increases $H\mathrm{_s}$, it also increases the grazing-geometry coercivity, worsening the agreement of that parameter with experiment. The discrepancy in perpendicular coercivities was similarly related to $K\mathrm{_{u1}^{TbCo}}$ and $K\mathrm{_{u2}^{TbCo}}$. Another feature that could not be reproduced by the simulations was the tilting of the experimental loops as the TbCo layer thickness is reduced. This is likely related to the presence of domains, with defects that can pin domain walls and enable gradual switching of the net sample magnetization, yielding a slope in $M(H)$. Domains were not included in the simulations as the domain widths in the samples (on the order of several $\mu$m, see Supplementary material) were an order of magnitude larger than the lateral size of the simulation space (256\,nm$\times$256\,nm). The exclusion of domains results in the simulated magnetization reaching a point (\textit{e.g.}, point 3 in Fig. \ref{fig:mumax_20nm_perp_switching}) where increasing the applied field strength any further induces a very rapid switching of the sample magnetization direction. Nonetheless, the qualitative agreement between simulation and the range of different measured loops allows us to deduce plausible magnetic configurations within the bilayers.

Figure \ref{fig:mumax_20nm_perp_switching} shows the magnetic structure at several key points, labelled 1--4, in the simulated perpendicular $M(H)$ loops for bilayers with $D=20$ nm, of both TbCo compositions. We note that at remanence (point 2), the local magnetic moment \textbf{m} rotates from in-plane in the SmCo layer to out-of-plane in the TbCo layer over a thickness of 6-8 nm (3-4 rows in the figure). This is in line with the experimental critical thickness values of 6.6 nm and 7.2 nm for bilayers with $x=0.19$ and $x=0.24$ (Table \ref{tab:Hcbulk_Dc}, Fig. \ref{fig:Hc_vs_Dinverse} (b)-(c)). However, the magnetic structure for the two compositions differs dramatically near the SmCo-TbCo interface. 
Indeed, for $x=0.25$, the net moments of the TbCo ($\mathbf{m}_{\mathrm{TbCo}}$) and SmCo ($\mathbf{m}_{\mathrm{SmCo}}$) layers are in antiparallel alignment at the interface. This is related to the fact that the TbCo composition is above $x_{\mathrm{comp}}$, which means that in the TbCo layer, the Co moments 
($\mathbf{m}_{\mathrm{Co}}$) are antiparallel to $\mathbf{m}_{\mathrm{TbCo}}$, while in the ferromagnetic SmCo layer, $\mathbf{m}_{\mathrm{Co}}$ is always parallel to $\mathbf{m}_{\mathrm{SmCo}}$\cite{alebrand2012,hansen_clausen_much_rosenkranz_witter_1989}. This results in a competition between exchange and dipolar interactions. Dipolar interactions between net moments, $\mathbf{m}_{\mathrm{TbCo}}$ and $\mathbf{m}_{\mathrm{SmCo}}$, favor parallel alignment at the interface. On the other hand, Co-Co exchange interactions favor parallel alignment of all $\mathbf{m}_{\mathrm{Co}}$, which would result in antiparallel alignment of $\mathbf{m}_{\mathrm{TbCo}}$ and $\mathbf{m}_{\mathrm{SmCo}}$. The XMCD measurements and simulations thus indicate that Co-Co exchange interactions dominate at the SmCo-TbCo interface, resulting in parallel alignment of the Co moments across the interface in all cases, above and below the compensation composition. This is in agreement with conclusions in previous studies \cite{orehotsky_schroder_1972,mizoguchi_1991,procter_magnus_andersson_sanchez-hanke_hjorvarsson_hase_2015,Kiphart2025_Co-TbCo} that TM-TM exchange interactions are primarily responsible for magnetic ordering in RE-TM alloys, outweighing RE-TM exchange, RE-RE exchange, and dipolar interactions.

The results presented here have focused on perpendicular switching due to its relevance for technological applications. Complementary results for switching along the grazing direction can be found in the Supplementary material, together with a comparison between simulated and experimental $M(H)$ loops at a range of oblique angles for the bilayer with 12 nm Tb$_{0.25}$Co$_{0.75}$. These additional results serve primarily to further strengthen the evidence that the simulations provide a credible model of the magnetic switching process.

\section{Conclusions}
It has been shown that by depositing amorphous TbCo thin films on top of a 20 nm SmCo layer in the presence of an in-plane magnetic field, the critical TbCo layer thickness, below which the magnetic anisotropy is entirely in-plane, increases from around 2-3 nm to 6-8 nm for compositions around the room temperature compensation point $x_{\mathrm{comp}}\approx 0.22$. Furthermore, the presence of the SmCo underlayer results in a lowered coercivity in Co-dominated TbCo, and possibly a shift upwards in $x_{\mathrm{comp}}$, relative to corresponding TbCo films without an underlayer. This study thus presents a new route for separately tuning these parameters, both of which may be important for technologies based on AOS and spintronics, where TbCo is already considered a candidate material.

Micromagnetic simulations reproduce the key features in selected experimental element-specific $M(H)$ loops, and thus provide a credible model of the remanent magnetization structure and magnetic switching behavior within the bilayers. For applications where magnetic switching is of fundamental importance, having a detailed model of the switching process is critical. Furthermore, the simulations reveal that the key difference between bilayers with $x<x_\mathrm{comp}$ and $x>x_\mathrm{comp}$ is that above the compensation point, Co-Co exchange interactions dominate at the SmCo-TbCo interface, resulting in antiparallel alignment of the net moments of the two RE-TM layers. This relationship between the sign of the interlayer coupling and the TbCo composition serves to add yet another degree of control over the magnetic properties of the film.

\section*{Acknowledgements}
This research used resources of the Advanced Light Source (magnetic spectroscopy beamline 6.3.1), a U.S. DOE Office of Science User Facility under contract no. DE-AC02-05CH11231.  Bj{\"o}rn Erik Skovdal and Matteo Menniti are thanked for their help collecting XMCD data, Marcos Moro at the Tandem Laboratory in Uppsala for help with RBS measurements, and Andreas Frisk for providing access to unpublished measurements of the Tb$_{0.25}$Co$_{0.75}$ saturation magnetization. F.M. acknowledges funding from the Icelandic Research Fund, grants no. 174271, 217843 and 2410333. Financial support from the Swedish Research Council (VR contracts 621-2013-3927 and 2017-03725), The Swedish Foundation for International Cooperation in Research and Higher Education (STINT contract IG2009-2012) and the Carl Trygger Foundation (contract CTS 15:26) is gratefully acknowledged by G.A. The authors have no conflicts of interest.

\clearpage
\bibliography{references}

\end{document}